\documentclass{article}

\usepackage{graphicx}%
\usepackage{multirow}%
\usepackage{hyperref}
\usepackage{amsmath,amssymb,amsfonts}%
\usepackage{amsthm}%
\usepackage{mathrsfs}%
\usepackage[title]{appendix}%
\usepackage{xcolor}%
\usepackage{textcomp}%
\usepackage{manyfoot}%
\usepackage{booktabs}%
\usepackage{algorithm}%
\usepackage{algorithmicx}%
\usepackage{algpseudocode}%
\usepackage{listings}%
\usepackage{lineno}
\usepackage{soul}
\sethlcolor{yellow}

\usepackage[ backend=biber, style=numeric, sorting=none ]{biblatex}
\usepackage{geometry}
\newcommand{\keywords}[1]{%
  \par\medskip
  \noindent\textbf{Keywords:} #1
}

\begin{document}
\title{Recent developments in Particle Flow Calorimetry - A snapshot\footnote{The authors of this article did not use AI assistance.}}
\author{Mary Cruz Fouz$^1$ and Roman P\"oschl$^2$}

\date{%
\begin{footnotesize}
    $^1$Centro de Investigaciones  Energ\'eticas, Medioambientales y Tecnol\'ogicas (CIEMAT), Madrid, Spain\\%
    $^2$IJCLab, Universit\'e Paris-Saclay, CNRS/IN2P3, Orsay. France\\[2ex]%
    \today
\end{footnotesize}
}










\maketitle

\begin{abstract}
The Particle Flow Paradigm is a driver for most if not all detector concepts for current and future colliders. There are several approaches to implement particle flow in detectors. These include a high three-dimensional segmentation or the emphasis on measuring subcomponents of jets with high precision. This article reviews briefly the status of the various approaches mainly based on material shown at the LCWS2025 in Valencia.
\end{abstract}


\section{Introduction}\label{sec:intro}

Particle flow seeks to reconstruct every single particle of the final state of a particle collision. Therefore, the measurement of e.g. final state jets can be based on the sub-detector that is best suited for a given final state particle. Particle flow is to be contrasted with energy flow which is based on a global comparison between the momentum of tracks and the total energy in a calorimeter~\cite{videau:in2p3-00069714}. Energy flow can still be considered as the predecessor of particle flow. It was developed in experiments such as ALEPH at LEP~\cite{ALEPH:1994ayc} and H1 at HERA~\cite{H1:1997vke} in the 80's and 90's of the last century. At the time calorimeters could only be coarsely segmented which prevented an individual reconstruction of final state particles. Particle flow calorimeters became available mainly through the following technological developments: 

\begin{itemize}
    \item Progress in semi-conductor detectors allowing for producing pixelated sensors at large scale with high reliability;
    \item Advances in photo-detectors represented by the remarkable progress of silicon photomultipliers;   
    \item Progress on micro pattern gas detectors allowing for a fine segmentation of the readout plane; 
    \item Progress in micro electronics leading to multi-channel ASICs that integrate the entire signal processing chain and allow for handling a comparatively large number of cells.  
\end{itemize}

The detector R\&D for particle flow calorimeters has been advanced by the CALICE collaboration and is now continued in the DRD Calo Collaboration. Naturally, the developments will benefit from experience with the operation of LHC detectors and the ongoing construction of the CMS High-Granularity CALorimeter (HGCAL)~\cite{Amendola:2025tyi}.
The described progress allows for constructing highly-granular calorimeters featuring of the order of $10^8$ readout channels that are at the same time (almost) $4{\rm \pi}$ hermetic. 


The hardware progress is accompanied by the development of powerful reconstruction algorithms such as Pandora PFA (Particle Flow Algorithm)~\cite{Thomson:2009rp} or ARBOR~\cite{Ruan:2013rkk}. While these algorithms are developed for detectors at $e^+e^-$ colliders, there exist also attempts for PFA at hadron colliders. It is however to be emphasised that the goals at these different types of colliders are different. While the benign environment at $e^+e^-$ colliders allows for focusing on the actual event reconstruction, the prime goal at hadron colliders is to separate the hard scattering from background provoked by pile-up due to multiple proton-proton interactions within the same bunch.
This article focuses on the status and future of particle flow algorithms at future $e^+e^-$ colliders. The overall goal at these colliders is to reach a jet energy resolution of 3-4\% over the entire energy range between the Z-pole and several TeV. It will draw from material shown at the LCWS2025. However, given the rapid development in the field, it will also refer to results published elsewhere.  

\section{State of the art}\label{sec2}

At detector level a jet is an object consisting of tracks produced by final state charged particles and calorimeter signals produced by either charged or neutral particles. The actual jet energy resolution thus receives contributions from different types of measurements 

\begin{equation}
\sigma_{jet} = \sqrt{\sigma^2_{track} + \sigma^2_{elm.} + \sigma^2_{had.} + \sigma^2_{confusion}}
\end{equation}

With future detectors at $e^+e^-$ colliders the precision of the measurement of charged particles will, up to particle momenta of around 100\,GeV, be dominated by precise track information giving rise to $\sigma_{track}$. Photons and neutral hadrons on the other hand can only be measured by calorimeters that feature in general an electromagnetic and a hadronic section. The uncertainties in the measurement give rise to $\sigma_{elm.}$ and $\sigma_{had.}$, respectively. It is intuitively clear that the correct association of detector signals to individual particle types is of paramount importance. However, with increasing momentum, jets get increasingly more collimated. Signals in the calorimeters produced by jet particles will increasingly overlap and compromise the particle separation. This overlap is encoded in the term  $\sigma_{confusion}$. It is the goal of the interplay between hardware and algorithm development to minimise this confusion term. 

\begin{figure}[h]
\centering
\includegraphics[width=0.49\textwidth]{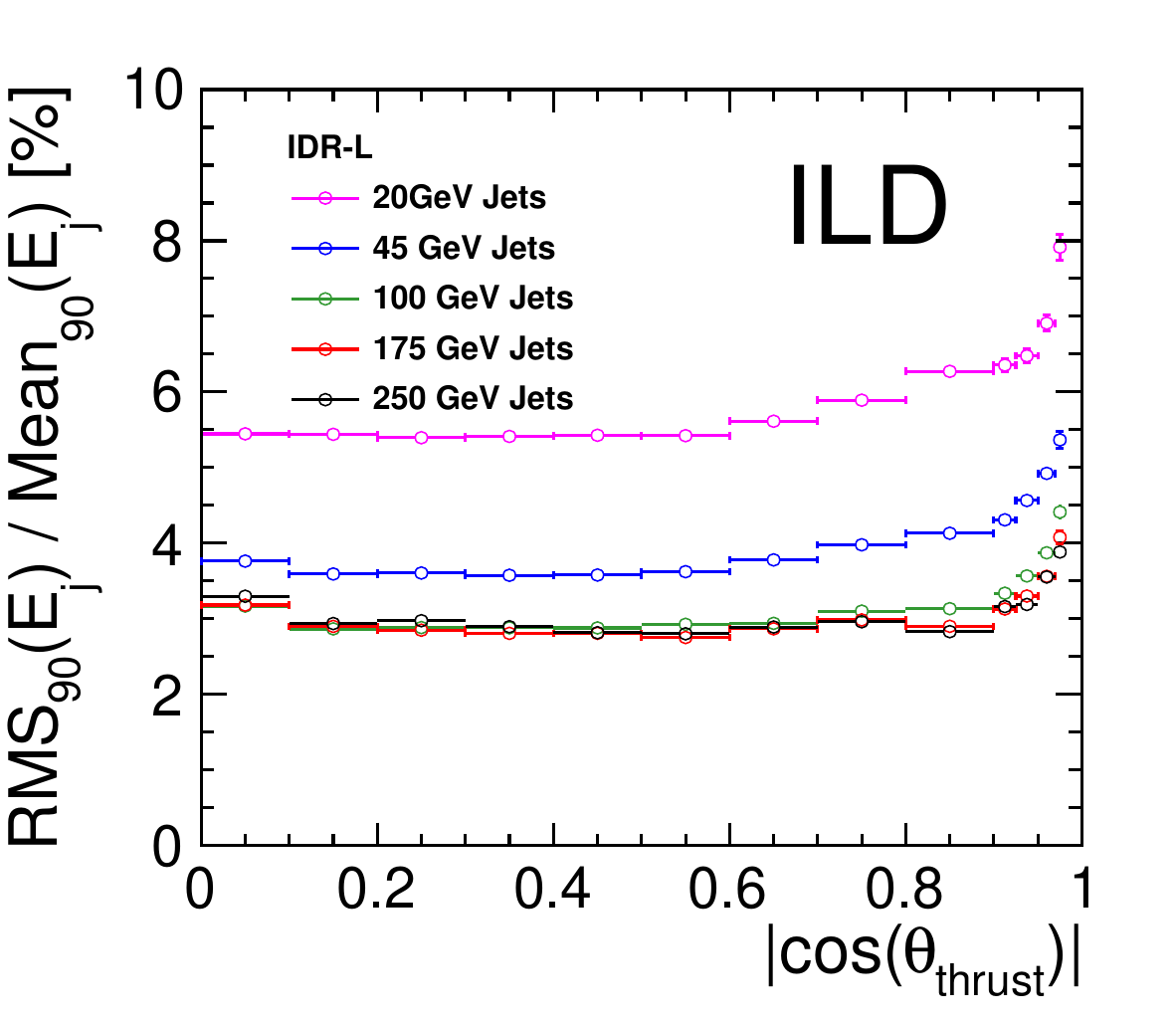}
\includegraphics[width=0.49\textwidth]{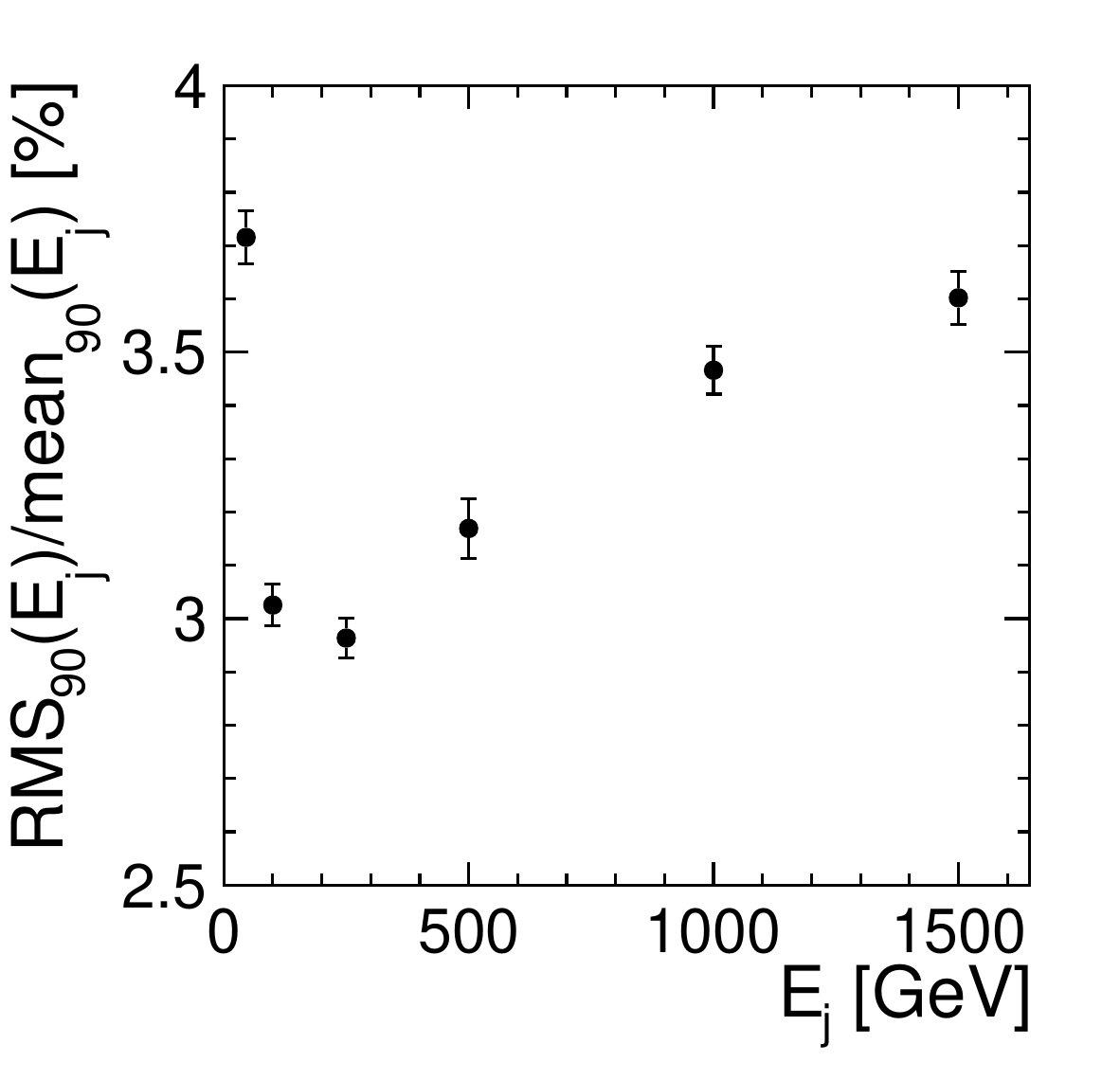}
\caption{
Left: Jet energy resolution in full simulation of the ILD concept as a function of the jet-polar angle for different jet energies. Right: Jet energy resolution in the barrel region of the CLICdp detector.}\label{fig:ild-jetres}
\end{figure}

Currently, the particle flow algorithm with the best performance is Pandora PFA. Fig.~\ref{fig:ild-jetres} shows the jet energy resolution obtained for the ILD detector~\cite{ILD:2025yhd, ILDConceptGroup:2020sfq} concept published in the Interim Design Report~\cite{ILDConceptGroup:2020sfq}, which may serve here as a reference. In ILD the signals from charged particles are collected by a pixel vertex detector and a TPC. The calorimeter system is composed of an electromagnetic section based on a silicon-tungsten, called SiW-ECAL hereafter, with lateral silicon-pad dimensions of ${\rm 5\times5\,mm^2}$. The depth of the electromagnetic section corresponds to one hadronic interaction length. The electromagnetic section is complemented by a hadronic section based on stainless-steel plates as absorber and plastic scintillating tiles with lateral dimension ${\rm 30\times30\,mm^2}$ as active material. The depth of the hadronic section corresponds to 4.5 hadronic interaction lengths.
Further, the electromagnetic section is longitudinally segmented in up to 30 layers while the hadronic section is longitudinally segmented in 48 layers. Note, that ILD considers alternatives for both sections, scintillating strips for the electromagnetic section and resistive plate chambers for the hadronic section. The results shown in Fig.~\ref{fig:ild-jetres} demonstrate that ILD has the potential to reach 3-4\% over the energy range up to 250\,GeV. Results produced for CLIC~\cite{Pitters:2017tsk, Marshall:2012ry} using also Pandora PFA show that this excellent jet energy resolution is maintained even for jets with energies up to 1.5\,TeV. The CLIC detector, called CLICdp, is based on the same calorimeter technologies as ILD. However, it is designed for higher centre-of-mass energies and therefore its SiW-ECAL features 40 layers instead of 30 layers. The main difference between ILD and CLICdp is the central tracking system. CLICdp proposes silicon tracking.

Note for completeness that similar precisions are obtained with the ARBOR algorithm~\cite{Ruan:2013rkk} that is in particular widely used in CEPC Detector Studies, see for example~\cite{CEPCStudyGroup:2025kmw}. 

\section{Alternative approaches for Particle Flow Calorimeters \label{sec:altern}}

\begin{figure}[h]
\centering
\includegraphics[width=0.49\textwidth]{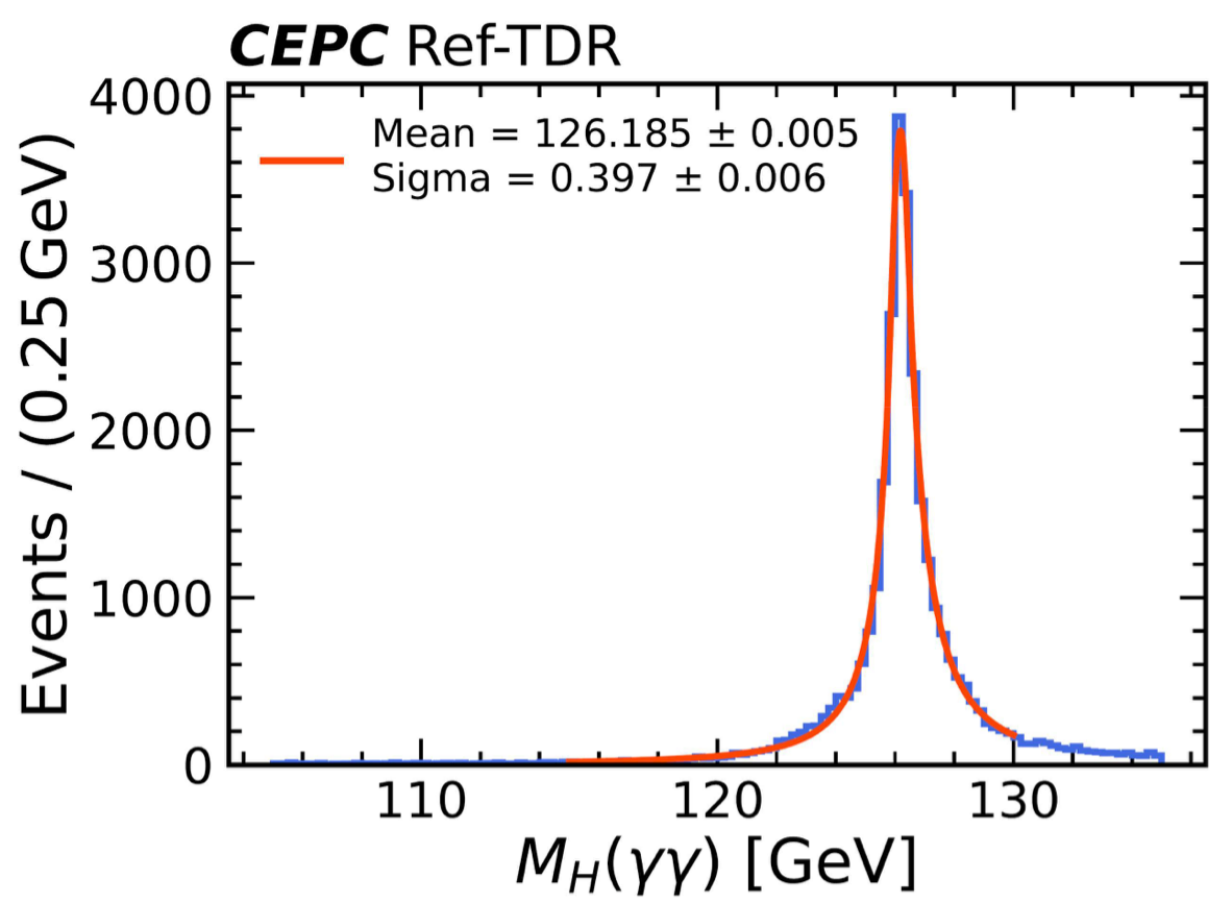}
\includegraphics[width=0.49\textwidth]{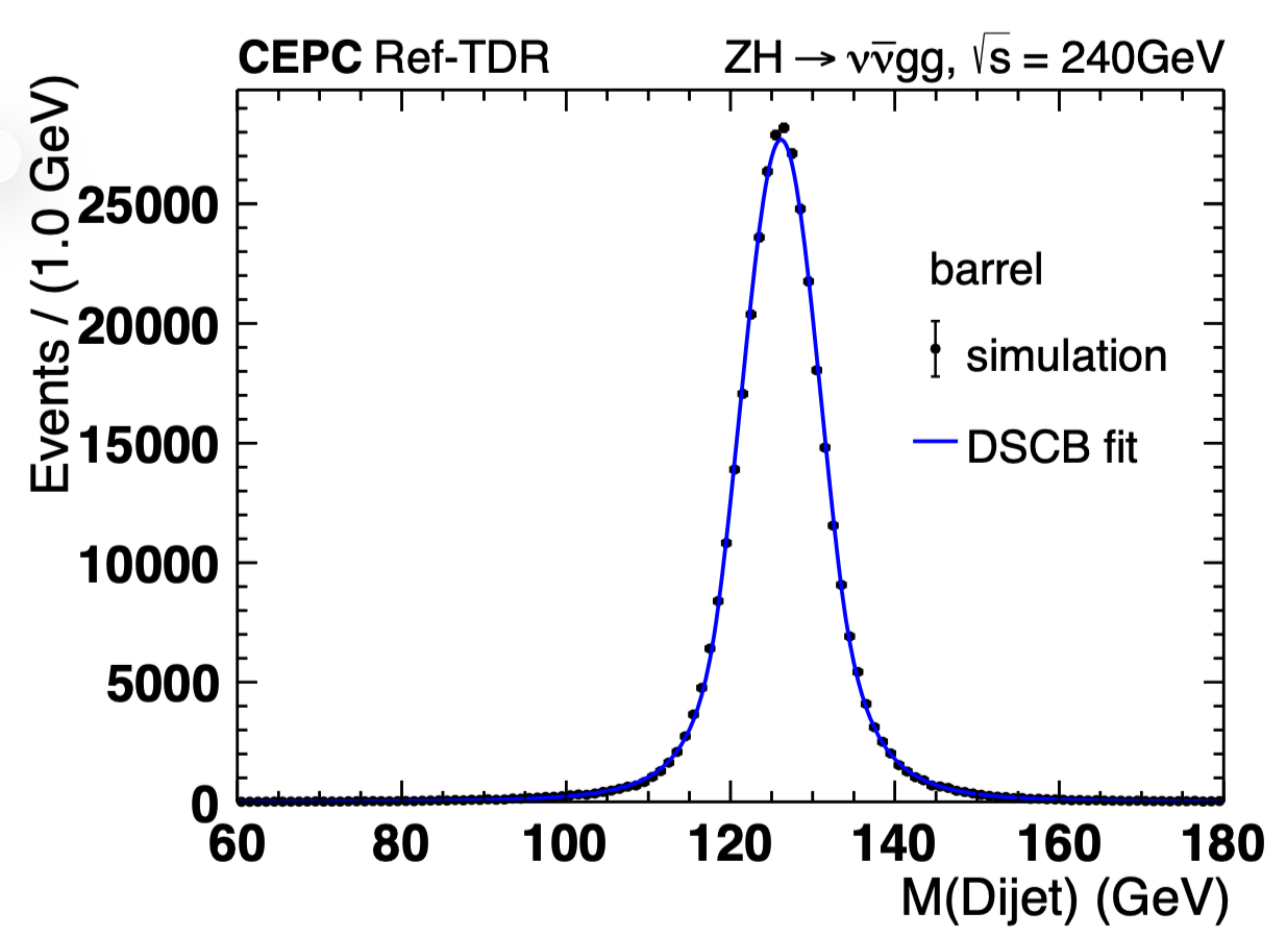}
\caption{
Results obtained in full simulation of the Crystal/Glass Scintillator calorimeter of the CEPC Reference Detector for a centre-of-mass energy of ${\rm \sqrt{s}=240\,GeV}$. Left: Boson-Mass-Resolution for $H\to \gamma\gamma$ decays.  Right: Boson-Mass-Resolution ${\rm H \to gg}$ in the barrel region of the CEPC Reference Detector.}\label{fig:cepc-bmr}
\end{figure}

The most intensively studied option of the ILD concept features a silicon-tungsten electromagnetic section and a scintillating tile hadronic section. Put simply, ILD is emphasising the capability of particle separation to minimise $\sigma_{confusion}$ while maintaining a modest intrinsic electromagnetic and hadronic energy resolution of around $15\%\sqrt{E {\rm [GeV]}}$ and $40-45\%\sqrt{E {\rm [GeV]}}$, respectively. The latter could be improved by software compensation techniques but this is beyond the scope of this article.
Another approach chosen for example by the CEPC Reference Detector~\cite{CEPCStudyGroup:2025kmw} is to improve on the intrinsic electromagnetic and hadronic energy resolution, minimising thus $\sigma_{elm.}$ and $\sigma_{had.}$. This approach is motivated by the observation that up to jet energies of around 100\,GeV the intrinsic energy resolution of the calorimeters dominate over the confusion term~\cite{Tran:2017tgr}. A jet energy of 100\,GeV corresponds roughly the maximal jet energy expected at a centre-of-mass energy of 240\,GeV which is the main target of CEPC since this is about the threshold energy for the Higgs-strahlungs process 
$e^+ e^- \to H Z$ ($Z$ = Z-Boson, $H$=Higgs Boson). 
In the CEPC Reference Detector the silicon-tungsten electromagnetic section is ``replaced" by crystal bars (either BSO or BGO) of dimension ${\rm 15\times15\times40\,mm^3}$. Crystals lead to an electromagnetic energy resolution of around $3\%\sqrt{E {\rm [GeV]}}$. This detector thus targets final state photons and the electromagnetic subcomponent of a jet. The hadronic section is composed of glass-scintillator tiles. Due to recent progress particularly in China, the light yield of scintillating glasses is now becoming competitive. The electromagnetic energy resolution of this type of calorimeter is worse than for, e.g. BGO crystals  but better than for plastic scintillators. While ILD and CLICdp have chosen the actual jet energy resolution as a figure of merit, the CEPC study has chosen the so-called boson mass resolution as the figure of merit. Fig.~\ref{fig:cepc-bmr} shows in the left part the spectrum obtained for $H\to \gamma\gamma$ decays at ${\rm \sqrt{s}=240\,GeV}$ and in the right part the spectrum obtained for ${\rm H \to gg}$. For the latter a Boson-Mass Resolution of 3.87\% for ${\rm |\cos \theta_{jet}|< 0.85}$ is achieved. Both results were obtained with the Cyber PFA algorithm~\cite{Song:2026fpp} that has been developed for the CEPC Reference Detector. CyberPFA aims mainly at resolving the ambiguities in the hit position that is intrinsic to the strip design of the calorimeter of the   electromagnetic section of the calorimeter of the CEPC Reference Detector.    

The approach that an intrinsically excellent electromagnetic energy resolution is essential to catch the electromagnetic subcomponent of a jet is challenged by the fact that calorimeters with higher granularity are still superior in particle separation and angular resolution. The electromagnetic energy component is to a large fraction carried by close-by photons produced in $\pi^0$ decays.
If the angular resolution of a given detector is better than its energy resolution, the energy measurement can be scaled using the angular information or by a kinematic fit, expected to deliver superior results, see e.g.~\cite{KORZECKA2000606}.
A typical benchmark used is the separation power between $B^0$ and $B_s$ mesons. The decays under study are $B^0 \to D^-_s \pi^{+}$ and $B^0_s \to D^{\pm}_{s} \pi^{\mp}$ with subsequent decays $D^{\pm}_s \to \phi (K^+ K^-) \rho^{\pm} (\pi^{\pm}\pi^0)$\footnote{The arguments given here apply correspondingly to $B^0 \to D^-_s K^{+}$ and $B^0_s \to D^{\pm}_{s} K^{\mp}$, respectively}. In future detectors the charged mesons will be measured with very high precision. Therefore, the precise measurement of the kinematics of the $\pi^0$ plays a pivotal role for distinguishing the B mesons.    

\begin{figure}[h]
\centering
\includegraphics[width=0.98\textwidth]{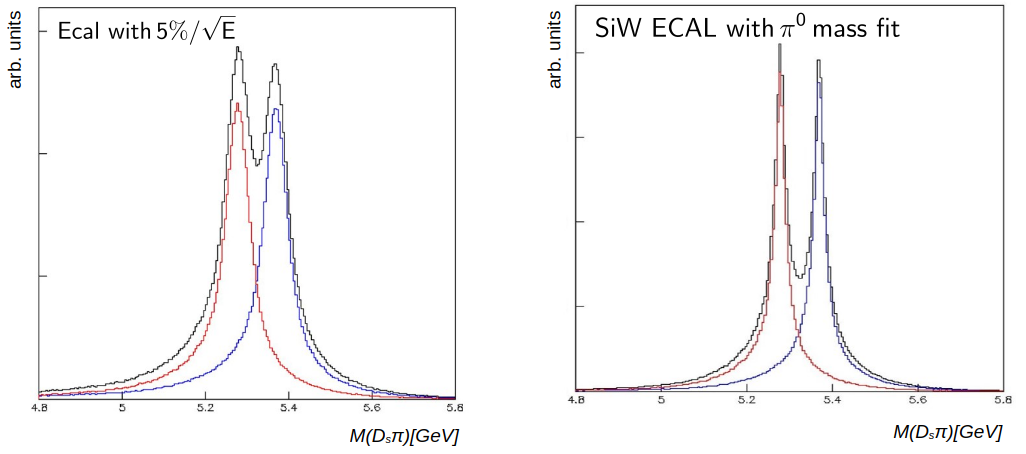}
\caption{
Invariant mass spectra of the $D_s\pi$ system produced in the decay of $B^0$ or $B^0_s$ for different types of calorimeters. On the left-hand side as obtained with calorimeter providing $5\%/\sqrt{E}$ electromagnetic energy resolution. On the right-hand side as obtained with the SiW-ECAL proposed for the ILD concept. Both results are obtained for a centre-of-mass energy of ${\rm \sqrt{s}=m_Z}$.}\label{fig:mdspi}
\end{figure}

Figure~\ref{fig:mdspi} summarises a case study on this separation that was presented at the LCWS2025~\cite{Brient:2026akq}. On the left hand side the result obtained by a typical crystal calorimeter \`a la CEPC with 5\% electromagnetic energy resolution is shown. The right-hand side shows the separation based on the SiW-ECAL as proposed for ILD. With the high granularity the two photons from the $\pi^0$  decay can be well identified and subject to a kinematic fit with the known $\pi^0$ mass as constraint. In this study the high granularity allows for a better separation than the calorimeter with 5\% electromagnetic energy resolution. Further information on the actual photon reconstruction will be given in Sec.~\ref{sec:timing}. 


\section{Recent developments}\label{sec:recent}

Particle flow algorithms like Pandora PFA or ARBOR allowed for a detailed assessment of the physics potential of Higgs factories over the last around 15 years. Recent developments either seek to improve or even to replace Pandora PFA and ARBOR in the future. The investigated avenues for improvements can be summarised under two major categories.

\begin{itemize}
    \item Machine Learning: Machine learning can be expected to significantly improve the pattern recognition in highly segmented calorimeters. An important tendency in this context is designing algorithms independent of the actual detector geometry. 
    \item Timing: Modern calorimeters allow for around 50\,ps time resolutions at cell level. Therefore, timing may serve as an additional coordinate to resolve overlapping signals from incident particles. 
\end{itemize}
Key elements of both categories will be outlined in the following. 


\subsection{Machine learning for particle flow algorithms}


The first consideration for the application of machine learning algorithms is the type of information provided to the different algorithms or otherwise said how to ensure the necessary ``context awareness" of the algorithm. The second consideration is the type of architecture that is optimal for the problem under study. 
"Human based" clustering and tracking ensures that knowledge about physics is known to the algorithm. Leaving this task to the machine learning algorithm may allow for exploiting hidden features of the data set that can only be extracted when a large set of parameters can be tuned at once. The different approaches will be illustrated at the following examples. 
\begin{itemize}
\item Machine Learning Particle Flow (MLPF)~\cite{Pata:2021oez} uses clusters and tracks as the input just as Pandora PFA or ARBOR do. However, the association between tracks and clusters. i.e. the formation of actual particle flow objects is left to machine learning algorithms. For this step tracks and clusters are organised in form of a graph and passed on to a Graph Neural Network (GNN)\footnote{As an extension to GNN would be hypergraph networks that extend a one dimensional graph to a two dimensional matrix that comprises the true particles and the set of calorimeter and tracker objects~\cite{Kakati:2024dun, DiBello:2022iwf}.}. GNN is a favoured network type for a set of sparse data like a collection of tracks and clusters\footnote{Note for completeness that MLPF is currently also investigating alternative architectures.}.  
\item More holistic approaches aim at reconstructing particle candidates directly from low-level detector information. One example is GravNet~\cite{Qasim:2021hex}. In first instance, GravNet was developed for the CMS HGCAL. As input to the machine learning network it concatenates hit position, hit time and the hit energy into a feature vector. A GNN generates new feature vectors from the input. The actual learning step of the network is supported by a method called ``Object Condensation"~\cite{Kieseler:2020wcq}. A given feature vector is assigned a charge using a free parameter $\beta$. This charge then allows for defining attractive or repulsive potentials that either accept the (maybe abstract) hit associated with the feature vector into a common object or  reject it. Like that objects are gathered around a common ``condensation" point. The defined potentials are also the central input to the loss function for the network training.      

The algorithm HitPF~\cite{Garcia:2026sqb} follows the approach of providing low-level detector information as input to the network. 
Since its ambition is to provide a full particle flow algorithm, HitPF adds tracker hits to the input. The feature extraction is delegated to a geometric algebra transformer (GATr) architecture~\cite{brehmer2023geometricalgebratransformer} that builds generalised vectors out of the input. These vectors encode spatial relations such as directions and relative orientations in order to construct a map of the event. For clustering and training HitPF also uses Object Condensation as introduced before.
\end{itemize}

\begin{figure}[h]
\centering
\includegraphics[width=0.98\textwidth]{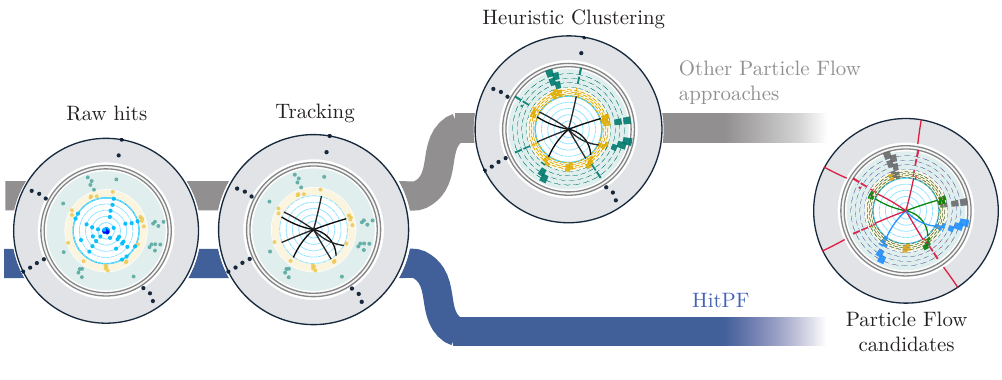}
\caption{
Flow of information for HitPF and approaches that implement  (heuristic) tracking and clustering steps to build particle flow objects. The illustration is taken from~\cite{Garcia:2026sqb}.
}\label{fig:hitpf-pipeline}
\end{figure}

From the previous description it is apparent that the different approaches imply different degrees of dependency on the detector geometry. Pandora PFA, ARBOR and also MLPF have a high degree of geometry dependency. MLPF supposes however that gross features of an event repeat themselves across different detector geometries and that the adaptation to updates or new detector geometries requires only some fine tuning. GravNet and HitPF are essentially independent of the detector geometry since they only use inputs that are common to any detector proposal in particle physics. Figure~\ref{fig:hitpf-pipeline} illustrates the difference in the information flow that leads to the formation of particle flow objects. It shows that HitPF skips the step of (heuristic) clustering and tracking.  

Recent results~\cite{Garcia:2026sqb} have shown improved performance of HitPF with respect to the traditional Pandora PFA reconstruction for simulated ${\rm Z \to q\bar{q}}$
events in the CLD detector, with significant gains in particle reconstruction efficiency and a reduction in fake rates, resulting in an improvement of about 22\% in the visible energy and invariant mass resolution.

\subsection{Precise timing and particle flow detectors \label{sec:timing}}

Modern timing devices that achieve precision of a few 10 to 100\,ps
as for example Low Gain Avalanche Diodes (LGADs)~\cite{Ali:2023roa} may turn imaging calorimeters into five-
dimensional detectors, covering space-time and energy. This precision is comparable to the
calorimeter cell size divided by the speed of light (1\,cm = 30\,ps × c).
To capitalise on the new technologies, existing particle flow algorithms are about to be extended beyond the
current state of the art. This implies using and developing further tools of pattern recognition, as for
example applied in computer vision. These algorithms typically use a standardised set of features
extracted from the calorimeter information (shower profiles, hit energy distribution etc.). These
features will be enhanced by the timing information, owing to the fact that a shower is not a simple
cluster, but a time ordered cluster similar to a tree with cell connections slower than light.

The photon reconstruction for the study presented in Sec.~\ref{sec:altern} is based on a selection of high-quality hits with geometry and timing-based selection. This selection aims at correctly identifying the seed of the electromagnetic shower generated by the photon and privileges hits next to the shower axis.  
The optimisation of the hit selection is work in progress but a time resolution of 25\,ps for the energy depositions of the photon seems to be necessary. Information on the photon selection that goes beyond the LCWS2025 presentation cited above can be found in~\cite{poeschl:calor2026}. 

\begin{figure}[h]
\centering
\includegraphics[width=0.98\textwidth]{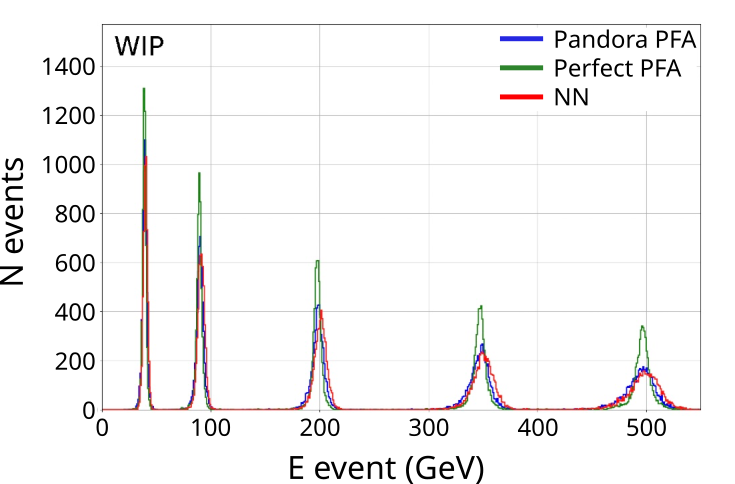}
\caption{
Jet energy Distributions for different jet energies obtained with Pandora PFA, a DGCNN based energy reconstruction (NN) and with Perfect PFA.
}\label{fig:dgcnn-distr}
\end{figure}

\begin{figure}[h]
\centering
\includegraphics[width=0.98\textwidth]{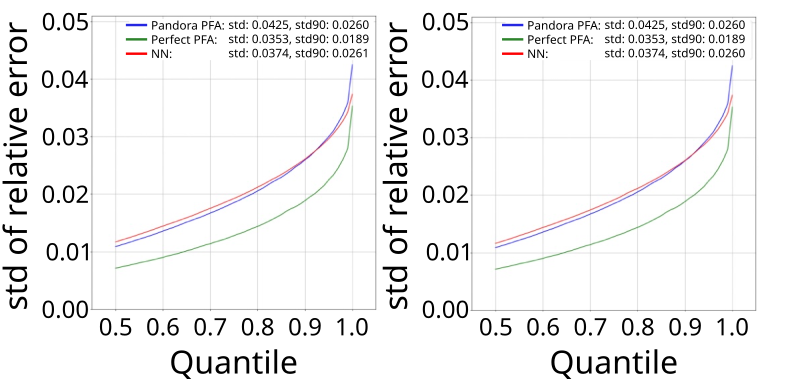}
\caption{
Jet energy resolution as a function of the quantile taken into account for its calculation. The left hand side shows the resolution without taking time information into account. The right hand side supposes a perfect time measurement for the calorimeter hits.  
}\label{fig:dgcnn-res}
\end{figure}

A study that applies machine learning techniques enhanced by the timing information of calorimeter hits in order to improve the jet energy resolution has been presented at the LCWS2025. The study has been carried out in the framework of the ILD concept. In this early phase of the study a perfect time measurement is assumed. This means that the hit time as provided by GEANT4 is used without further smearing or attempt to digitise the hit information. This therefore yields the ultimate improvement achievable with timing. 
The results are compared with the performance of Pandora PFA as well to what is expected from a ``Perfect PFA". The exact definition of ``Perfect PFA" in this context is under debate in the community but in broad terms the Monte Carlo truth information is used to associate tracking information with calorimeter information.  The neural network applied here is a Dynamic Graph Convolutional Neural Network (DGCNN). The input features can be consulted in Ref.~\cite{einhaus:lcws2025}.  
Figures~\ref{fig:dgcnn-distr} and~\ref{fig:dgcnn-res} show the current results of the study. While Fig.~\ref{fig:dgcnn-distr} shows the actual jet energy distribution for different jet energies Fig.~\ref{fig:dgcnn-res} gives the jet energy resolution integrated over all simulated jet energies as a function of the quantile of the energy distribution that has been taken into account. If the full distribution is taken into account the neural network seems to provide a better performance than Pandora PFA and gets even close to the performance of Perfect PFA. This may mean that the neural network can better handle outliers in the energy distribution. However, the standard introduced by Pandora PFA is to take only the 90\% quantile into account in order to reduce the sensitivity to outliers. For this quantile and all smaller quantiles, the neural network performs at most as good as Pandora PFA. On the other hand, this is still far from the performance of the Perfect PFA. 
Important in the context of this section is the influence of the timing information. The \underline{preliminary} conclusion of this study is that there is no visible gain from precise time information for jet energy reconstruction. 

For completeness further aspects on the usage of timing have to be pointed out. The timing information of calorimeters can also be exploited to measure the time of flight of final state particles, see e.g.~\cite{Wang:2024eji}, improving for example the particle identifications of detectors. A promising technology to improve the hadronic energy resolution of calorimeters is the so-called dual read out technology~\cite{Lee:2017xss, Albergo:2025exx}. In brief, dual readout means that scintillating light and Cherenkov light are collected to separate the electromagnetic and hadronic components of a hadron shower. The most advanced design for such a calorimeter is based on optical unsegmented fibres. However, particle separation benefits a lot from the longitudinal segmentation available for imaging calorimeters that have been discussed so far. Instead of explicitly providing an orthogonal third space coordinate, precise timing in case of dual readout calorimeters may allow for identifying the position at which a signal has been created along a fibre. This is essential to achieve a (virtual) longitudinal segmentation of the calorimeter and for providing 3 space coordinates and one energy coordinate as it is the case for the intrinsic design of imaging calorimeters.  A 2\,cm resolution along a fibre requires a time resolution of the order of 100\,ps.    



\section{Conclusion}\label{sec13}

Particle flow is the leading concept to ensure an optimal jet energy resolution. Different approaches emphasise different components of the jet composition. Examples given in this article are the high granularity or the precise measurement of the electromagnetic subcomponent of a jet. 

Nowadays, classical particle flow algorithms like Pandora PFA or ARBOR are challenged by modern pattern recognition algorithms based on machine learning techniques. Improvements are visible but the difference to what can be expected from a ``perfect" PFA is still sizeable. A central question is whether future designs of particle flow calorimeters need redesign to fully exploit the potential of modern algorithms. Another central question is whether precise timing can improve the performance of future granular calorimeters.  While the influence on jet measurements based on today's knowledge seems to be moderate there might be advantages for the reconstruction of individual photons. It is important to arrive soon at consolidated results since the introduction of precise timing has profound consequences for the layout of particle flow calorimeters, particularly on the design of electronics and cooling systems. 

\section*{Acknowledgements}

The authors would like to thank the organisers of the LCWS25 for the hospitality during the workshop and the opportunity to write this article. 

\section*{Declarations}


\begin{itemize}
\item Funding Statement: R.P. was supported by the French-German ANR-DFG project CALO5D under the Grant Agreement ANR-23-CE31-0023. M.C.F. was supported by Grant PID2024-158190NB-C22 funded by MICIU/AEI/10.13039/501100011033 and FEDER, UE.
\item Competing Interests Statement: The authors have no competing interests to declare that are relevant to the content of this article. 
\item Data Availability Statement: No Data associated in the manuscript.
\end{itemize}

\printbibliography

\end{document}